\documentclass[twocolumn]{aastex631}
\usepackage{amsmath,amssymb}
\shorttitle{Polarization and the Scattered Fraction}
\shortauthors{Zhang}
\newcommand{\src}{4U~1630$-$47}
\newcommand{\rg}{r_{\rm g}}
\newcommand{\fscat}{f_{\rm sc}}

\newcommand{\dd}{\mathrm{d}}
\newcommand{\tauref}{\tau_{75}}
\begin{document}
\title{X-Ray Polarization Can Rise with Energy Even as the Scattered Fraction Falls}
\correspondingauthor{Zhenyu Zhang}
\email{zhangzhenyu@nbu.edu.cn}
\author{Zhenyu Zhang}
\affiliation{Institute of Fundamental Physics and Quantum Technology, and School of Physical Science and Technology,\\Ningbo University, Ningbo, Zhejiang 315211, China}
\affiliation{Zhejiang Key Laboratory of Extreme Universe, and BINGO Center, Ningbo University, Zhejiang 315211, China}

\begin{abstract}
Does a rise in X-ray polarization with energy imply that a larger fraction of the observed light has scattered in a disk wind? Tracing polarized radiation from a thermal accretion disk around a Kerr black hole as it propagates and scatters in an equatorial wind, we find that polarization can rise even as the scattered fraction falls.
This is because, when scattered light dominates the observed polarization, an increase in the polarization degree of the scattered light can outweigh the effect of a decrease in the scattered fraction. After scattering in the wind, light emitted along the disk plane and light emitted toward the poles carry polarizations that partly cancel. We find that this cancellation weakens with increasing energy, making the scattered light more strongly polarized.
For an observer near the disk plane, Doppler shifts make the direct spectrum harder than the scattered spectrum. The scattered fraction therefore falls at higher energies, yet weaker cancellation can raise the net polarization degree.
We test this mechanism in the black hole binary \src. If the gas traced by absorption lines supplies all the scattering electrons, our high-spin models can reproduce the observed soft-band polarization while weaker cancellation accounts for part of the observed rise. If we allow a larger electron column, the same mechanism can explain nearly the entire observed rise while preserving the high soft-band polarization.
\end{abstract}

\section{Introduction}

The polarization of thermal X-rays can probe the innermost orbits of an accretion disk \citep{connors1980,dovciak2008}. Gravity bends some of this light back onto the disk \citep{cunningham1976}. Once reflected, this light can dominate the polarized flux above the thermal peak while carrying little of the total flux \citep{sk,taverna2020}. Reflection could thus help explain why the X-rays from the black hole binary \src\ are more strongly polarized at higher energies \citep{kraw2024}. In the soft state, IXPE measured a high polarization degree even at low energies and a nearly constant polarization angle across the band \citep{rawat2023,ratheesh2024}.

In addition to reflection from the inner disk, scattering in a disk wind can affect the polarization of the X-rays we observe. Absorption lines in the X-ray spectrum of \src\ provide direct evidence for such a wind \citep{kubota2007,trueba2019}. The wind redirects light emitted in other directions into our line of sight, where it combines with the light we see directly \citep{pod}. In a narrow disk wind, the polarization angles of the direct and scattered light differ by nearly $90^\circ$, so their polarizations partly cancel \citep{tomaru2024}. A wider wind intercepts light from a broader range of directions and can produce high net polarization even with a single scattering \citep{nitindala2025}.

\begin{figure*}[t]
\centering
\includegraphics[width=.985\textwidth]{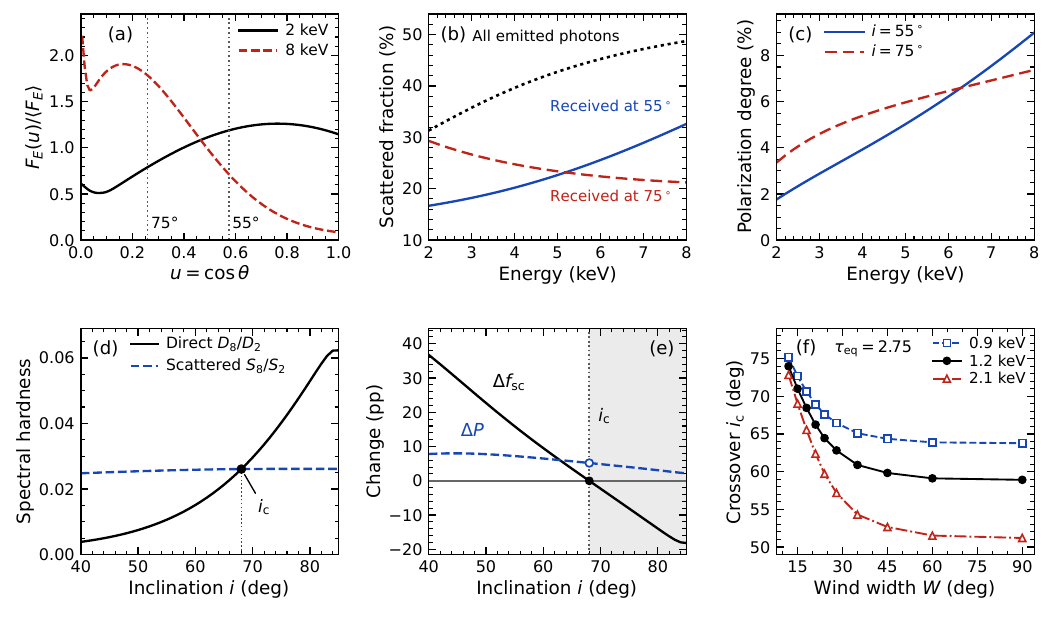}
\caption{How inclination changes the observed scattered fraction at $a_\ast=0.99$. Panels (a)--(e) use $W=24^\circ$, $\tau_{\rm eq}=1$ and $kT_{\max}=1.2$ keV. (a) Disk photon luminosity per solid angle relative to its hemispheric mean. Launch angle $\theta$ and inclination $i$ are measured from the disk axis. Dotted lines mark the two sightlines. (b) Fraction scattered among photons entering the wind at each energy (dotted) and among photons reaching each observer at that energy (colored). (c) Net polarization degree. (d) The direct and scattered beams have equal 8-to-2 keV photon flux ratios at $i_{\rm c}$. (e) Changes from 2 to 8 keV in percentage points (pp). In the shaded region, $\fscat$ falls and $P$ rises. (f) Crossover inclination versus wind width at three disk temperatures.}
\label{fig:grid}
\end{figure*}

Because of Doppler blueshifts, the wind receives the hardest radiation near the disk plane, where it is densest, making hard photons more likely to scatter than soft photons and potentially explaining the rise in polarization with energy \citep{nitindala2025,gnarini2026}. But if hard photons emitted by the disk are more likely to scatter in the wind, does it follow that a larger fraction of the hard photons reaching an observer have scattered?

In this Letter, we show that at moderate inclinations the observed scattered fraction can rise with energy, thereby increasing the polarization degree. Near the disk plane, the direct spectrum can be harder than the scattered one, reducing the scattered fraction at higher energies. The polarization degree can still rise. This is because the scattered light becomes more polarized as contributions from different emission angles cancel less. The gain can outweigh the drop in the scattered fraction. Finally, we use \src\ to investigate how large a rise in polarization the wind can produce while preserving the high polarization of the soft X-rays.

\section{How the scattered fraction depends on inclination}\label{sec:crossing}

Consider two observers viewing the same disk and wind at inclinations $i=55^\circ$ and $75^\circ$ to the disk axis. To compare the light they receive, we trace polarized thermal radiation from a Kerr disk, allowing one reflection for photons that return to the disk \citep{sk}. We sample six dimensionless spins $a_\ast$ from 0 to 0.99. Our reference disk has $a_\ast=0.99$ and peak local color temperature $kT_{\max}=1.2$ keV.

The distant wind sees the disk as a point source. We label each photon by its launch direction $u=\cos\theta$, where $\theta$ is measured from the disk axis. The hardest emission emerges near the plane ($u\simeq0$, Figure~\ref{fig:grid}a), where the radial Thomson depth peaks. We model this depth as a Gaussian in $u$,
\begin{equation}
 \tau(u)=\tau_{\rm eq}\exp[-u^2/(2\sin^2 W)] .
 \label{eq:wind}
\end{equation}
Here $W$ sets the angular width and $\tau_{\rm eq}$ is the equatorial depth. We denote the sightline depth by $\tau_{\rm los}=\tau(\cos i)$ and its value at $75^\circ$ by $\tauref$.

To see how optical depth affects the contrast between the two sightlines, we compare two reference winds with the same angular width, $W=24^\circ$. In the shallower wind, $\tau_{\rm eq}=1$ gives $\tauref\simeq0.82$ by Equation~(\ref{eq:wind}). For comparison we choose a deeper wind with $\tauref=2.25$ ($\tau_{\rm eq}\simeq2.75$) whose polarization at $75^\circ$ closely follows that of \src\ for the empirical continuum (Section~\ref{sec:amplitude}).

In both winds we follow all orders of Compton scattering by thermal electrons at $kT_e=0.875$ keV with no bulk motion (Appendix~\ref{app:transport}).

\subsection{Emitted and observed photons}

The disk emits a larger fraction of its hard photons toward the dense equatorial region. A photon entering the shallower wind at 8 keV is therefore more likely to scatter than one entering at 2 keV (dotted curve in Figure~\ref{fig:grid}b).

Now count photons at the energy $E$ they have on reaching the observer. Photons launched at $\theta=i$ that cross the wind without scattering form the direct beam $D_E$, including any that reflected off the disk. The scattered beam $S_E$ receives photons from many launch directions and, because Compton scattering changes photon energies, from a range of initial energies.

The observed scattered fraction is $\fscat=S_E/I$, where $I=D_E+S_E$. From 2 to 8 keV, $\fscat$ rises at $55^\circ$ but falls at $75^\circ$ (Figure~\ref{fig:grid}b). The net linear polarization degree $P=\sqrt{Q^2+U^2}/I$ rises in both views (Figure~\ref{fig:grid}c). At $75^\circ$, where $\fscat$ falls, $P$ more than doubles. The deeper wind shows the same contrast (Table~\ref{tab:vec}).

The opposite trends in the scattered fraction at the two inclinations follow from the relative hardness of the beams. Since $\fscat$ increases with $S_E/D_E$,
\begin{equation}
 \fscat(8)<\fscat(2)
 \quad\Longleftrightarrow\quad
 \frac{S_8}{S_2}<\frac{D_8}{D_2}.
 \label{eq:odds}
\end{equation}

At $55^\circ$ the wind redirects hard equatorial light into a direction where the direct spectrum is soft, so the scattered beam is harder. On the approaching side of the disk, the orbital velocity has a larger component toward the $75^\circ$ observer. The resulting blueshift greatly enhances the direct flux on the steep thermal tail \citep{munoz}, making the direct spectrum harder than the scattered one.

\begin{deluxetable}{cccccc}[t]
\tabletypesize{\footnotesize}
\setlength{\tabcolsep}{3pt}
\tablewidth{0pt}
\tablecaption{Two Sightlines through Each Reference Wind\label{tab:vec}}
\tablehead{\colhead{$\tauref$}&\colhead{$i$}&\colhead{$\tau_{\rm los}$}&\colhead{$\fscat$ (\%)}&\colhead{$P$ (\%)}&\colhead{Bound/IXPE}}
\startdata
0.82 & $55^\circ$ & 0.37 & $16.7\to32.6$ & $1.76\to8.99$ & 0.50\\
     & $75^\circ$ & 0.82 & $29.3\to21.2$ & $3.36\to7.38$ & 0.68\\
2.25 & $55^\circ$ & 1.02 & $41.8\to58.4$ & $2.02\to10.28$ & 0.63\\
     & $75^\circ$ & 2.25 & $72.2\to56.6$ & $3.99\to12.43$ & 1.06
\enddata
\tablecomments{The depths $\tauref$ and $\tau_{\rm los}$ refer to $75^\circ$ and the listed inclination $i$. Arrows run from 2 to 8 keV. The last column gives the model bound divided by the measured Stokes signal (Section~\ref{sec:amplitude}).}
\end{deluxetable}

\begin{figure*}[t]
\centering
\includegraphics[width=.985\textwidth]{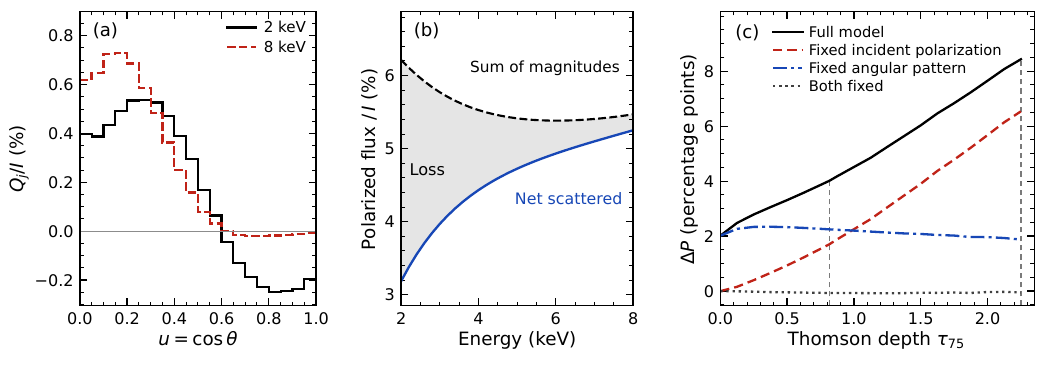}
\caption{Polarization at $i=75^\circ$ and $a_\ast=0.99$. Panels (a) and (b) use the shallower wind ($\tau_{\rm eq}=1$) and normalize fluxes by $I=D_E+S_E$. (a) Scattered Stokes flux $Q_j$ per launch interval of width $\Delta u=0.05$. Positive $Q$ is parallel to the projected disk axis. (b) Sum of the lengths of the $(Q_j,U_j)$ vectors (dashed) and length of their sum (solid). Shading shows the loss to cancellation. (c) Change in net polarization from 2 to 8 keV versus sightline depth. The controls hold the angular brightness pattern, incident polarization or both at their 2 keV values. Vertical dashed lines mark the reference winds.}
\label{fig:cancel}
\end{figure*}

\subsection{The crossover inclination}

As the observer approaches the plane, $D_8/D_2$ grows rapidly. Since the wind redirects light from many directions, $S_8/S_2$ changes little (Figure~\ref{fig:grid}d). The two ratios coincide at the crossover inclination $i_{\rm c}$.

At $i_{\rm c}$ the scattered fraction is the same at both energies, but $P$ rises by 5.2 percentage points in the shallower wind and 8.3 points in the deeper wind. Just beyond the crossover, $\fscat$ falls as $P$ rises (Figure~\ref{fig:grid}e).

To test how common this behavior is, we scan inclinations from $40^\circ$ to $85^\circ$ in $1^\circ$ steps at $a_\ast=0.99$, varying the wind profile, equatorial depth and disk temperature. All 924 configurations show a single crossover. In 759 of them, $\fscat$ rises at $55^\circ$ and falls at $75^\circ$ while $P$ rises at both inclinations, with all four changes exceeding three Monte Carlo standard errors in magnitude.

Wider winds intercept more soft light from high latitudes, so the direct spectrum overtakes the scattered spectrum at a lower inclination (Figure~\ref{fig:grid}f). At a fixed viewing angle, widening the wind alone can therefore turn an increase in $\fscat$ with energy into a decrease.

A hotter disk also lowers $i_{\rm c}$, whereas a higher spin at fixed disk temperature raises it throughout our grid. At fixed accretion rate, however, the disk heats up as the spin increases. These competing effects make $i_{\rm c}$ first fall and then rise in both reference winds.

We now return to the fixed-temperature grid to ask whether $P$ still rises on both sides of the crossover at lower spins. As $i_{\rm c}$ shifts with spin, we select the nearest sightline on each side where the change in $\fscat$ exceeds three Monte Carlo standard errors in magnitude. At $a_\ast=0.99$, $P$ rises on both sides in every configuration. At zero spin it falls on both sides in most configurations (Appendix~\ref{app:spin}). To understand the difference, we separate the polarization carried by each beam from the polarization lost when we add them.

\section{How the two beams set the polarization}\label{sec:cancel}

Consider first the scattered beam in the shallower wind at $75^\circ$ and $a_\ast=0.99$. Its share $\fscat$ of the total flux falls with energy. In units of total intensity, the beam's polarized flux is $\fscat$ times its polarization degree $P_{\rm sc}$ \citep{tomaru2024,nitindala2025},
\begin{equation}
 \fscat P_{\rm sc}=\frac{\sqrt{Q_{\rm sc}^2+U_{\rm sc}^2}}{D_E+S_E}.
 \label{eq:polflux}
\end{equation}
From 2 to 8 keV, $P_{\rm sc}$ rises from 10.9\% to 24.7\%, more than compensating for the drop in $\fscat$. The product $\fscat P_{\rm sc}$ therefore rises.

\subsection{Cancellation within the scattered beam}

The rise in $P_{\rm sc}$ can be traced to the directions in which the photons leave the disk. Take positive $Q$ along the projected disk axis. For unpolarized light scattered once in the Thomson limit and escaping freely, the azimuthally averaged $Q$ has the sign of $1-3u^2$ \citep{brown1977,nitindala2025}. Equatorial and polar illumination thus contribute with opposite signs.

To see how much cancellation persists with polarized illumination and multiple scattering, we sort scattered photons by launch direction into 20 equal intervals in $u$. At 2 keV negative $Q$ from high latitudes cancels much of the positive $Q$ from near the equator (Figure~\ref{fig:cancel}a). Few 8 keV photons leave the disk toward high latitudes, so the negative contribution nearly disappears.

Each interval contributes a Stokes vector $(Q_j,U_j)$. In units of total intensity, the sum of the vector lengths gives the polarized flux that would result if all the vectors were aligned. The length of their sum, $\fscat P_{\rm sc}$, gives the flux that survives cancellation (Figure~\ref{fig:cancel}b). The gap between the two curves shrinks from 3.03 to 0.22 percentage points. This reduction in cancellation allows $\fscat P_{\rm sc}$ to rise even as the sum of the lengths decreases.

\subsection{The role of the incident radiation}

Along this sightline, the net polarization rises nearly twice as much with the wind as it does for the disk alone. How much of the rise comes from the shift toward equatorial illumination at higher energies, and how much from the changing polarization of the incident light?

We fix each property in turn at its 2 keV value while preserving the direct spectrum (Figure~\ref{fig:cancel}c). In the shallower wind, fixing either the angular distribution or the incident polarization roughly halves the rise. Fixing both nearly eliminates it.

\begin{figure*}[t]
\centering
\includegraphics[width=.985\textwidth]{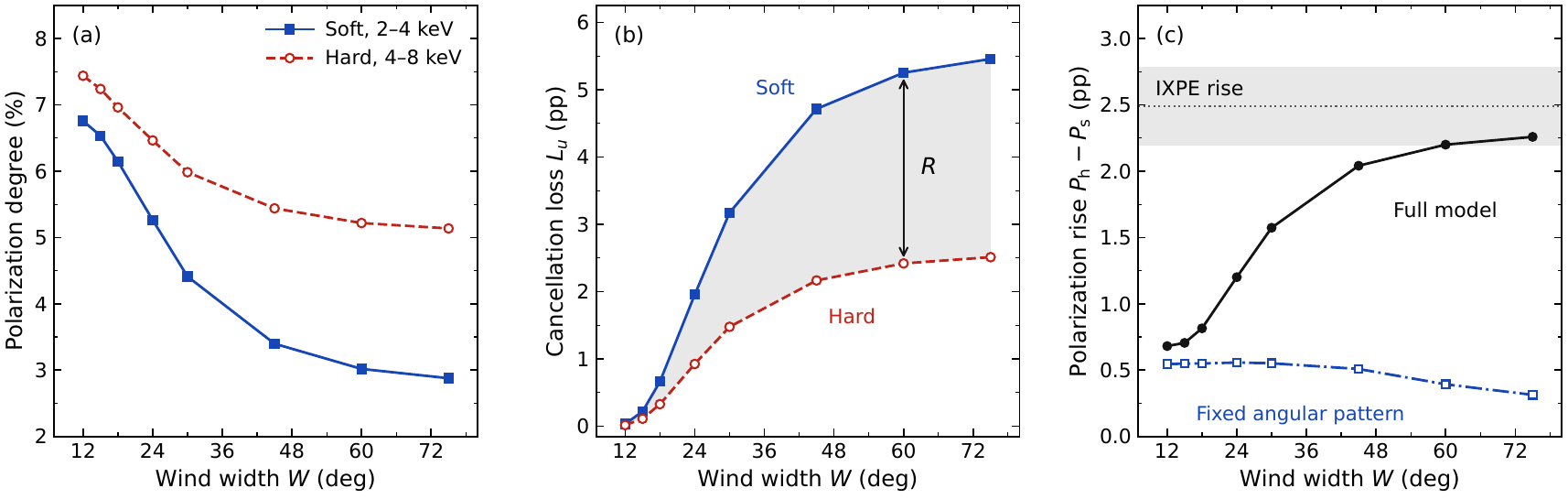}
\caption{Effect of wind width at fixed sightline depth $\tau_{\rm los}=0.938$, inclination $i=75^\circ$, spin $a_\ast=0.99$ and disk temperature $kT_{\max}=1.2$ keV. (a) Polarization in the two IXPE bands. (b) Loss $L_u$ from cancellation among launch directions in each band. The vertical separation $R$ gives the contribution of weaker cancellation to the rise. (c) Hard minus soft polarization for the full disk model and for a fixed angular brightness pattern taken at 2 keV. The horizontal band shows the measured rise in \src\ with its $1\sigma$ uncertainty. Differences are in percentage points (pp).}
\label{fig:width}
\end{figure*}

As the wind deepens, scattered light supplies more of the flux and the rise becomes more sensitive to the angular distribution of the incident radiation. In the deeper wind, fixing the angular distribution removes most of the rise, whereas fixing only the incident polarization leaves most of it intact.

To isolate the polarization produced by the wind itself, we illuminate it with unpolarized light and treat scattering as elastic. Even in this limit, the polarization in the deeper wind more than triples while the scattered fraction falls.

\subsection{Cancellation between the beams}

The scattered beam alone cannot explain why the polarization trend changes with spin. In the shallower wind at $75^\circ$, $\fscat P_{\rm sc}$ rises by about two percentage points whether $a_\ast=0$ or $0.99$. The net polarization, however, falls at zero spin and rises at high spin. At 8 keV, the direct and scattered contributions to $Q/I$ largely cancel at zero spin but reinforce each other at high spin.

Reflection of returning radiation can alter the polarization of either beam and hence the degree of cancellation. To isolate its effect, we repeat the calculation at $a_\ast=0.5$ with and without reflection. The crossover inclination hardly changes. At $75^\circ$, reflection has little effect on either the decline in $\fscat$ or the rise in $\fscat P_{\rm sc}$.

The difference emerges when we add the direct beam. Without reflection, the two beams cancel more strongly at 8 keV than at 2 keV. Reflection weakens this extra cancellation enough to turn a decline in $P$ into a rise.

\section{Wind width and the polarization rise}\label{sec:amplitude}

How much of the polarization rise in \src\ can weaker cancellation within the scattered beam explain? For this mechanism to produce a large rise, substantial polarization must cancel at low energies (Figure~\ref{fig:cancel}b), where the observed polarization is already high.

We use the soft-state observation of \src\ by the Imaging X-ray Polarimetry Explorer \citep[IXPE,][]{ixpe2022}. Summing $Q$ and $U$ separately in each band gives $P_{\rm s}=6.76\pm0.19$\% in the soft band (2--4 keV) and $P_{\rm h}=9.25\pm0.23$\% in the hard band (4--8 keV). The rise $P_{\rm h}-P_{\rm s}$ is $2.49\pm0.30$ percentage points. We fold the model Stokes spectra through the IXPE response and calculate $P$ in the same way.

All four examples in Table~\ref{tab:vec} show a rise. To test whether the polarization is strong enough, we bound the 2--8 keV Stokes signal along the mean polarization direction for any continuum. The ratio of this upper bound to the IXPE measurement (last column) exceeds unity only for the deeper wind at $75^\circ$. Weighting this model with the observed continuum gives $\chi^2=202.4$ for 179 degrees of freedom in the normalized $Q,U$ spectra.

\begin{figure*}[t]
\centering
\includegraphics[width=.97\textwidth]{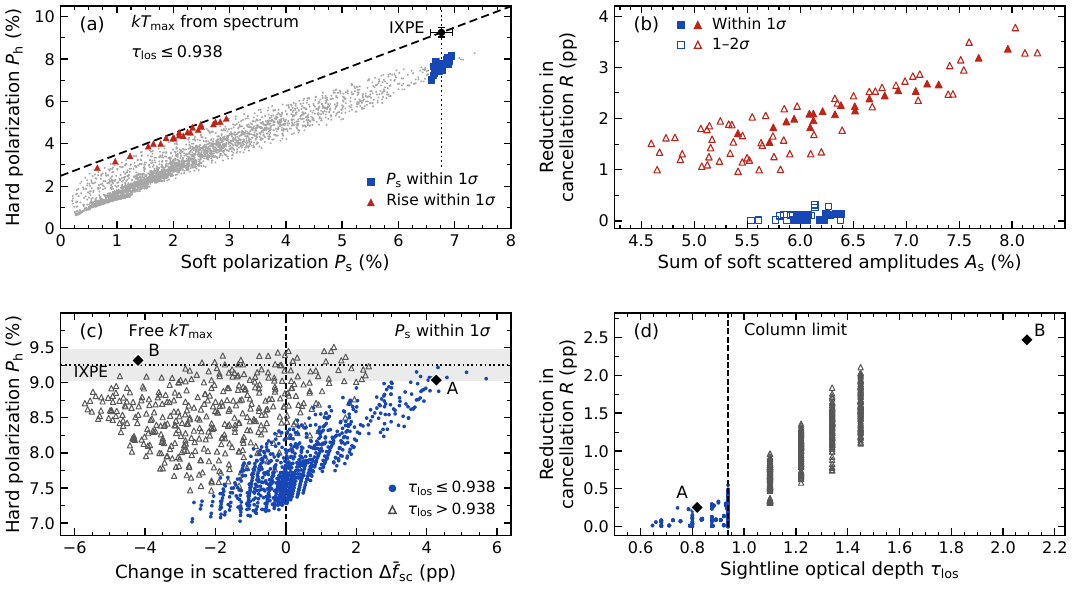}
\caption{Polarization of \src. (a) Squares and triangles mark models matching the measured soft polarization (dotted) and rise (dashed), respectively, within $1\sigma$. (b) Gain $R$ from weaker cancellation versus soft polarized flux $A_{\rm s}$ before cancellation, recomputed with independent paths. Open symbols extend each selection to $2\sigma$. (c,d) With disk temperature free and a common empirical continuum, we retain models matching $P_{\rm s}$ within $1\sigma$. Panel (c) compares $P_{\rm h}$ with the change in scattered count fraction. Shading marks the IXPE $1\sigma$ range. Panel (d) shows $R$ versus sightline depth. Diamonds mark models A and B.}
\label{fig:bands}
\end{figure*}

\subsection{Holding the direct beam fixed}

If the gas traced by the absorption lines supplies all the scattering electrons, the sightline depth falls short of the $\tau_{\rm los}=2.25$ required by the deeper wind. With 1.2 free electrons per hydrogen nucleus, the ionized hydrogen column $N_{\rm H}$ gives $\tau_{\rm los}=1.2\sigma_{\rm T}N_{\rm H}$. Two photoionization analyses of the same spectra give different columns \citep{ratheesh2024,kour}. We adopt the upper end of the larger estimate, $\tau_{\rm los}=0.938$.

To see whether a wider wind can reproduce the rise at this smaller depth, we vary $W$ at fixed $\tau_{\rm los}$. This changes how much high-latitude light the wind scatters without altering the direct beam. For the reference disk at $i=75^\circ$, we increase $W$ from $12^\circ$ to $75^\circ$, adjusting $\tau_{\rm eq}$ by Equation~(\ref{eq:wind}). We weight all eight spectra with the same empirical continuum.

At every width the scattered fraction is smaller in the hard band. Widening the wind lowers $P$ in both bands, but more steeply in the soft band (Figure~\ref{fig:width}a). The predicted rise thus approaches the IXPE value even as the soft polarization falls well below the measurement.

\subsection{How much polarization cancels in each band}

Why does widening the wind lower the soft polarization even as the scattered fraction in that band increases? We quantify cancellation within the scattered beam as in Figure~\ref{fig:cancel}b. In each band $b$, we normalize the scattered Stokes vectors from the launch intervals by the total band intensity. The sum of their lengths, $A_b$, gives the polarized flux before cancellation, and the length of their sum gives the flux that survives. The difference is the loss $L_{u,b}$ to cancellation. The contribution of weaker cancellation to the rise is
\begin{equation}
 R=L_{u,{\rm s}}-L_{u,{\rm h}}\leq L_{u,{\rm s}} .
 \label{eq:release}
\end{equation}
The gain equals the soft-band loss if cancellation vanishes in the hard band.

In the narrowest wind, almost no polarization cancels in the soft band (Figure~\ref{fig:width}b). As the wind widens, more light from high latitudes scatters toward the observer. This light contributes most strongly in the soft band, where it opposes the polarization from equatorial illumination. The soft-band loss therefore grows faster than the hard-band loss. In the widest wind, $R$ even exceeds the net rise because the sum of the vector lengths decreases with energy.

We can keep the fraction of disk light reaching high latitudes constant with energy by fixing the angular brightness pattern at its 2 keV shape. The rise then stays below 0.56 percentage points at every width (Figure~\ref{fig:width}c).

\pagebreak
\section{The soft polarization of \texorpdfstring{\src}{4U 1630-47}}\label{sec:column}

In Figure~\ref{fig:width}, the narrowest wind reproduces the soft polarization of \src, whereas the widest comes closest to reproducing the rise. To explain both through weaker cancellation, a wind must still yield a high $P_{\rm s}$ after substantial cancellation. We therefore compare the soft polarized flux available before cancellation, $A_{\rm s}$, across a wider range of winds and viewing angles.

\subsection{How much polarized flux survives}

We adopt the two spins $a_\ast=0.96$ and 0.99 suggested by spectroscopy of \src\ \citep{das26,kour}. For each spin we vary the wind profile, equatorial depth and inclination, adding sightlines chosen to sample specific values of $\tau_{\rm los}$. Applying the limit $\tau_{\rm los}\leq0.938$ leaves 3082 models in total (Appendix~\ref{app:response}). For each geometry, we choose the disk temperature that minimizes the Poisson deviance of the IXPE counts and use the resulting absorbed spectrum to weight the polarization in each band.

We first select the models that reproduce $P_{\rm s}$ within $1\sigma$ (Figure~\ref{fig:bands}a). Even the largest rise in this group, 1.26 percentage points, is only about half the observed value. We then select models that match the observed rise within $1\sigma$. All models in this second group have $P_{\rm s}<3\%$. In most of them, the scattered fraction falls as $P$ rises from 2 to 8 keV.

The two groups supply similar amounts of soft polarized flux before cancellation (Figure~\ref{fig:bands}b). In models that match $P_{\rm s}$, most of this flux survives, leaving little room for a rise through weaker cancellation. Much more of this flux cancels in models that match the observed rise. In this second group, the median contribution $R$ from weaker cancellation is about twenty times that in the first.

\subsection{Two ways to produce a large rise}\label{sec:examples}

For winds that preserve the observed $P_{\rm s}$, can a larger scattered fraction in the hard band make up for the small contribution from weaker cancellation? Varying the disk temperature changes the relative hardness of the two beams and hence the energy dependence of the scattered fraction. A cooler disk places the IXPE bands farther out on the thermal tail, where the equatorial flux is particularly sensitive to Doppler shifts.

We now allow the disk temperature to vary independently of the geometry and sample additional inclinations and sightline depths. We weight all polarization spectra with the same empirical continuum as in Figure~\ref{fig:width}. For models within $1\sigma$ of the measured $P_{\rm s}$, we compare $P_{\rm h}$ with the change in scattered count fraction from the soft to the hard band, $\Delta\bar f_{\rm sc}$.

On the expanded grid, 786 models satisfy both the column limit and the soft-band criterion (Figure~\ref{fig:bands}c). Weaker cancellation contributes at most 0.55 percentage points to the rise in these models. Even so, ten of them also match the hard polarization within $1\sigma$. All ten have cool disks ($kT_{\max}=0.90$--$0.95$ keV) and a larger scattered fraction in the hard band.

In model A, the wind supplies more polarized flux as the scattered fraction rises. Weaker cancellation accounts for only 0.25 percentage points of the 2.25-point rise.

Weaker cancellation can play a much larger role if the scattering column exceeds that traced by the absorption lines (Figure~\ref{fig:bands}d). In model B ($\tau_{\rm los}=2.09$), $A_{\rm s}$ is nearly twice as large as in model A. Much of this extra polarization cancels, so both models give $P_{\rm s}\simeq6.8\%$.

From the soft to the hard band, the scattered fraction in model B falls by almost as much as it rises in model A. Although $A_{\rm h}$ is slightly smaller than $A_{\rm s}$ in model B, the loss to cancellation drops by nearly half. Weaker cancellation thus accounts for almost the entire rise in polarization (2.47 of 2.52 percentage points).

\section{Discussion and conclusions}

We used general relativistic ray tracing and Monte Carlo simulations to study how equatorial winds affect the X-ray polarization of black hole accretion disks. Above a critical inclination, Doppler blueshifts make the direct spectrum harder than the scattered spectrum. The scattered fraction then falls with energy, but the net polarization can rise as the scattered light becomes more strongly polarized. For \src, we reproduced the polarization measured in both IXPE bands with either a rising or a falling scattered fraction.

To understand how polarization can rise as the scattered fraction falls, we distinguish two forms of cancellation. The first occurs within the scattered beam. At low energies, polar and equatorial illumination produce opposing polarizations. At high energies, equatorial illumination dominates and the cancellation weakens. In our models, a single disk produces this change in illumination. \citet{tomaru26} found a similar effect in a neutron star binary, where the disk and the stellar boundary layer illuminate different parts of the wind. The second form of cancellation occurs between the direct and scattered beams. Depending on black hole spin, their polarizations can reinforce or partly cancel each other. Reflection of returning radiation can weaken this cancellation enough to reverse the trend in net polarization.

For \src, the IXPE polarization measurements alone cannot tell us which band has the larger scattered fraction. The high soft-band polarization nevertheless limits how much cancellation can occur within the scattered beam for a given electron column. With the column constrained by absorption lines, our models match both bands only if the scattered fraction rises with energy. If fully ionized gas supplies additional electrons, weaker cancellation at higher energies could explain nearly the entire polarization rise even as the scattered fraction falls.

One way to distinguish these explanations is to determine whether the disk inclination of \src\ exceeds the critical value. Spectroscopic estimates of the disk inclination differ \citep{das26,kour}, and the critical inclination depends on the wind model. We assumed a Gaussian optical depth profile and neglected bulk motion, which could alter photon energies and scattering angles. With independent constraints on inclination and electron column, dynamical wind models could test whether weaker cancellation explains most of the observed rise.

\begingroup
\ifnumlines\else\let\internallinenumbers\relax\fi
\begin{acknowledgments}
\textit{Acknowledgments.}
We thank Zelin Zhang for helpful discussions.
This work was supported in part by the National Natural Science Foundation of China (NSFC Grant Nos.~12275004, 12547127, 12588101, and 12605110), the Ningbo Science and Technology Bureau (Grant No.~2024DJRC010009), and the Postdoctoral Science Preferential Funding of Zhejiang Province (Grant No.~ZJ2026086).
\end{acknowledgments}
\endgroup

\par\smallskip\noindent\textit{Data and code availability.}
The IXPE (ObsID~01250401) and NICER (ObsID~5501010107) data are publicly available from NASA's \href{https://heasarc.gsfc.nasa.gov/}{HEASARC}.
The routines for Kerr ray tracing, disk reflection, and wind scattering are available on \href{https://github.com/zhenyuzhang98/kerr-wind-polarization/tree/d7d0e94028ed0f4ef473e417666eeb1562b301a2}{GitHub} \citep{kerrwind}.

\par\smallskip\noindent\textit{AI disclosure.}
OpenAI Codex (GPT-6.3 Astra) assisted with literature review, coding and language improvements. Responsibility for the final manuscript text lies entirely with the authors.

\clearpage
\appendix
\counterwithin*{equation}{section}
\renewcommand{\theHequation}{app.\Alph{section}.\arabic{equation}}
\section{Illumination and wind transport}\label{app:transport}

The disk extends from the prograde innermost stable circular orbit to $60\rg$, where $\rg=GM/c^2$. We set $T_{\rm col}(r)=T_{\max}[\mathcal F(r)/\max\mathcal F]^{1/4}$ using the local radiative flux $\mathcal F(r)$ of a relativistic thin disk with zero torque at its inner edge \citep{page1974,gralla2020}.

Integrating over the disk image gives the primary photon spectrum per unit solid angle in direction $u=\cos\theta$,
\begin{equation}
 F_E^{\rm prim}(u)\propto E^2\int\frac{(1+2.06\mu_{\rm em})\,\dd\Omega}
 {\exp[E/(g kT_{\rm col})]-1}.
\end{equation}
Here $\dd\Omega$ is the apparent solid angle of a lensed image element, $g=E/E_{\rm em}$ the energy shift, and $\mu_{\rm em}$ the emission cosine in the disk frame. The initial polarization is perpendicular to the plane containing the ray and disk normal, with degree $0.1171(1-\mu_{\rm em})/(1+3.582\mu_{\rm em})$ \citep{chandrasekhar1960,nitindala2025}. We parallel transport the polarization vector \citep{gelles} and take positive $Q$ along the projected disk axis.

Unless stated otherwise, we allow one disk return with multiple elastic scatterings in a conservative, semi-infinite electron atmosphere. At each $u$ we add the primary and reflected Stokes spectra before wind transport, giving $F_E=F_E^{\rm prim}+F_E^{\rm ret}$.

\subsection{Wind transport and Stokes sums}

The wind fills the upper hemisphere from $r_{\rm in}$ to $10r_{\rm in}$ with density proportional to $r^{-2}$ at fixed $u$. The equatorial plane absorbs incident photons. We sample $u$ uniformly and weight each ray by $F_E(u)$. We draw straight paths in Thomson depth and reweight them with the total cross section $\sigma(E)$ averaged over Maxwell--J\"uttner electron velocities.

The transmission is $T_E(u)=\exp[-\tau(u)\sigma(E)/\sigma_{\rm T}]$. At $u_o=\cos i$, the direct spectrum is $D_E=T_E(u_o)F_E(u_o)$. Averaging the scattering probability $1-T_E(u)$ over the emitted photons gives the dotted curve in Figure~\ref{fig:grid}b,
\[
 \frac{\int_0^1 F_E(u)[1-T_E(u)]\,\dd u}{\int_0^1 F_E(u)\,\dd u}.
\]

We generate photon paths forward, then work backward from each output energy to recover the incident energy. Let $\boldsymbol n_i$ and $\boldsymbol n_o$ denote the incoming and outgoing directions at a collision. For electron velocity $\boldsymbol\beta c$ and Lorentz factor $\gamma$, the photon energies in the electron frame are $E'_j=D_j E_j$, with $D_j=\gamma(1-\boldsymbol\beta\cdot\boldsymbol n_j)$ for $j=i,o$. At scattering angle $\Theta'$ in this frame,
\begin{equation}
 \eta=\frac{E'_o}{E'_i}=1-\frac{D_o E_o(1-\cos\Theta')}{m_ec^2},\qquad
 E_i=\frac{D_o E_o}{D_i\eta},\qquad
 \frac{\dd E_i}{\dd E_o}=\frac{D_o}{D_i\eta^2}.
\end{equation}
The Jacobian $\dd E_i/\dd E_o$ maps photon number spectra onto the output grid. At each collision we rotate the Stokes basis into the scattering plane, apply the polarized Klein--Nishina matrix in the electron frame and weight the flux toward the observer by the escape probability, accounting for possible reentry into the shell.

For each reference wind we use 16 independent batches of $10^5$ paths and 100 bins in $u$. For the shallower wind we reuse the paths at 31 energies from 2 to 8 keV.

Grouping the bins into launch intervals $j$, we write $z_j=(Q_j+\mathrm{i}U_j)/I$, with $I=D_E+S_E$ for all intervals. We define $z_{\rm d}$ analogously for the direct beam and set $z_{\rm s}=\sum_jz_j$. The net polarization degree, the scattered polarized flux per unit total intensity and the loss to cancellation among launch directions are
\begin{equation}
 P=|z_{\rm d}+z_{\rm s}|,\qquad
 \fscat P_{\rm sc}=|z_{\rm s}|,\qquad
 L_u=\sum_j|z_j|-|z_{\rm s}|.
 \label{eq:deficits}
\end{equation}
Figure~\ref{fig:cancel}b uses 20 equal intervals in $u$. At $75^\circ$, varying the number of intervals from 10 to 100 changes the reduction in cancellation, $L_u(2)-L_u(8)$, by less than 0.05 percentage points.

In Figure~\ref{fig:cancel}c we fix the angular pattern by replacing $F_E(u)$ with $F_E(u_o)F_2(u)/F_2(u_o)$, preserving the direct spectrum. We fix the incident polarization by using the 2 keV values of $Q/I$ and $U/I$ at each $u$. We apply these changes separately and together. We sample $\tauref$ from 0 to 2.25 in steps of 0.125 plus the exact depth of the shallower wind. All four calculations share 16 batches of $10^5$ paths at each positive depth.

\subsection{Crossover estimation and numerical checks}\label{app:inclination}

At $a_\ast=0.99$ we combine the 11 wind profiles, 14 equatorial depths and six disk temperatures in Appendix~\ref{app:response}. Each calculation includes one disk return. We evaluate both beams at 2 and 8 keV and locate $i_{\rm c}$ by interpolating $\ln[(S_8/S_2)/(D_8/D_2)]$ linearly in inclination across zero.

For each wind we reuse 16 independent batches of 5000 paths across temperatures and inclinations. We estimate errors by deleting one batch at a time, using the same deletion for paired quantities. For four of the 154 winds on the $1^\circ$ grid, some paths require incident energies outside the tabulated range. These paths receive zero weight.

Let $\Delta$ denote the 8 keV value minus the 2 keV value. On either side of $i_{\rm c}$ we select the nearest inclination with $|\Delta\fscat|$ above three standard errors, independently of $P$. In all 1848 views, $\Delta P$ exceeds seven standard errors and is at least 1.00 percentage point. All 96 decreases in $P$ above three standard errors on the full grid occur at $i\ge80^\circ$.

At fixed temperature and equatorial depth, increasing $W$ from $12^\circ$ to $90^\circ$ lowers $i_{\rm c}$ by $10^\circ$--$22^\circ$. At fixed wind, raising $kT_{\max}$ from 0.9 to 2.1 keV lowers $i_{\rm c}$ by $1.8^\circ$--$12.6^\circ$.

Independent runs at the 11 inclinations shared by all winds in the column grid recover one crossing with $P$ rising on both sides in all 924 cases. The median and maximum absolute shifts in $i_{\rm c}$ are $0.08^\circ$ and $0.97^\circ$. For five winds spanning the extremes of width and depth, a separate reflection grid, 640,000 paths per wind and $0.25^\circ$ steps near the crossings give shifts below $0.23^\circ$ in all 30 tests.

For the reference winds we interpolate the hardness ratios and $\Delta P$ using the photon histories from Table~\ref{tab:vec}. Replacing only the direct hardness curve of the shallower wind by that of the deeper wind shifts $i_{\rm c}$ from $68.0^\circ$ to $67.6^\circ$. Replacing only the scattered curve gives $64.8^\circ$, close to the deeper wind's $64.5^\circ$.

\subsection{Elastic scattering of unpolarized disk light}\label{app:elastic}

To isolate polarization produced by the wind, we use unpolarized primary disk light and omit returning radiation. We assume elastic Thomson scattering by stationary electrons. Reflection symmetry gives $\langle U\rangle=0$, so $P=|Q|/I$ in the symmetry limit.

In the deeper reference wind ($a_\ast=0.99$, $kT_{\max}=1.2$ keV), the fraction of emitted photons that scatter rises from 57.9\% at 2 keV to 83.7\% at 8 keV. Over the same range, the scattered fraction seen at $75^\circ$ falls from 72.8\% to 57.3\%, while $P_{\rm sc}$ rises from 5.0\% to 19.3\% and $P$ from 3.61\% to 11.06\%.

An independent calculation follows $10^8$ photons from the same disk to escape or loss. For $|\cos i-\cos75^\circ|<0.010$, the two calculations agree in both $\fscat$ and $Q/I$ at each endpoint to within 1.5 combined Monte Carlo standard errors.

\section{From the disk and wind to IXPE band polarizations}\label{app:response}

\subsection{Stokes parameters and count fractions}

We use Astropy \citep{astropy} to read IXPE Level 2 events (ObsID~01250401, v03). All three detectors share 514 good-time intervals (461.6 ks). For each detector $d$ and channel $c$, we sum $(N,Q,U)$ in a $60''$ source aperture and a $180''$--$240''$ background annulus. We subtract $1/7$ of the annulus sums to obtain the net $(N,Q,U)_{dc}$. The source and background second-moment matrices add with weights 1 and $1/49$.

The response $\mathcal{R}_{dck}$ maps 275 true-energy cells $k$ over 1--12 keV into 30 channels of width 0.2 keV over 2--8 keV, accounting for effective area, aperture losses and redistribution. For an absorbed photon spectrum $F_k$, the fraction of counts in channel $c$ from cell $k$ is
\begin{equation}
 w_{dck}=\frac{\mathcal{R}_{dck}F_k}{\sum_l\mathcal{R}_{dcl}F_l}.
 \label{eq:weight}
\end{equation}
Let $z_k=(Q_k+\mathrm{i}U_k)/I_k$ be the model polarization, $\mu_{dk}$ the modulation factor and $\psi$ the rotation of the model on the sky. The expected complex Stokes parameter per event and the mean modulation factor are \citep{kislat2015,rankin2022}
\begin{equation}
 m_{dc}=e^{2\mathrm{i}\psi}\sum_k w_{dck}\mu_{dk}z_k,\qquad
 \bar\mu_{dc}=\sum_k w_{dck}\mu_{dk}.
 \label{eq:event}
\end{equation}
For the deeper wind at $75^\circ$ in Section~\ref{sec:amplitude}, we fit one $\psi$ to the three sets of 30 pairs $(Q/N,U/N)_{dc}$ using the $2\times2$ covariance of each pair. The band polarization degrees are independent of this rotation.

To obtain the polarization degree in band $b$, we sum over detectors and channels before taking the magnitude. We use the measured net counts $N_{dc}$ for both the data and the model,
\begin{equation}
 P_b^{\rm obs}=\frac{\left|\sum_{dc\in b}(Q_{dc}+\mathrm{i}U_{dc})\right|}{\sum_{dc\in b}N_{dc}\bar\mu_{dc}},\qquad
 P_b^{\rm mod}=\frac{\left|\sum_{dc\in b}N_{dc}m_{dc}\right|}{\sum_{dc\in b}N_{dc}\bar\mu_{dc}} .
 \label{eq:band}
\end{equation}
We propagate the joint counting covariance of $(N,Q,U)$ through each ratio and add the variances of the disjoint bands. The hard minus soft polarization angle is $-0.42^\circ\pm1.08^\circ$.

For the scattered count fraction $\bar f_{{\rm sc},b}$, we average $\fscat$ over energies with weights $w_{dck}$, then over channels and detectors with weights $N_{dc}$, omitting the modulation factor.

For the upper panels of Figure~\ref{fig:bands}, $F_k$ in Equation~(\ref{eq:weight}) is each model's absorbed spectrum. For the IXPE data, Figure~\ref{fig:width} and the lower panels of Figure~\ref{fig:bands}, we use a common empirical spectrum.

We fit the counts with a natural cubic spline in log flux with 15 knots over 1.6--8.4 keV, fixed tails, two relative normalizations and a fixed Fe/Ni transmission template from NICER observation 5501010107. Relative to detector 1, the gain slope shifts are $-0.00121$ and $+0.00121$ for detectors 2 and 3, with offsets of 20.1 and 9.9 eV. For source and background means $s$ and $b$ in the aperture, the Poisson means in the aperture and annulus are $s+b$ and $7b$. We profile the background separately in each channel.

\subsection{Upper bound on the Stokes signal in Table~\ref{tab:vec}}

For Table~\ref{tab:vec} we project the measured 2--8 keV Stokes vector along the mean polarization direction $\alpha=18^\circ$ before correcting for modulation. The projection is $Z=\sum_{dc}(Q_{dc}\cos 2\alpha+U_{dc}\sin 2\alpha)$, or $2.582\pm0.050$\% per net count.

The expected projection per photon from cell $k$ cannot exceed $\mu_{dk}|z_k|$. We therefore choose nonnegative channel weights $v_{dc}$ that bound the signal at each true energy,
\begin{equation}
 \sum_c v_{dc}\mathcal{R}_{dck}\ \geq\
 |z_k|\mu_{dk}\sum_c\mathcal{R}_{dck}
 \quad\hbox{for each } d,k .
 \label{eq:upper}
\end{equation}
Summing over $k$ and $d$ with weights $F_k\geq0$ gives the bound $\mathbb E[Z]\leq\mathbb E[\sum_{dc}v_{dc}N_{dc}]$.

For each detector we number the channels 0--29 in order of increasing energy and minimize $\sum_c v_{dc}\exp[-0.2\max(c-7,0)]$ subject to Equation~(\ref{eq:upper}) and $0\leq v_{dc}\leq1$. Inserting the measured net counts gives the ratio $\sum_{dc}v_{dc}N_{dc}/Z$ in the last column of Table~\ref{tab:vec}. We use 600,000 paths per wind and 39 energy nodes.

\subsection{Polarization cancellation in the IXPE bands}\label{app:bandloss}

For launch interval $j$ we replace $z_k$ in Equation~(\ref{eq:event}) by $z_{j,k}=(Q_{j,k}+\mathrm{i}U_{j,k})/I_k$. The denominator $I_k$ includes both beams. We sum the resulting complex contributions over the band and divide by the common denominator in Equation~(\ref{eq:band}) to obtain $z_{j,b}$. The same procedure gives $z_{{\rm d},b}$ for the direct beam.

The sum $A_b$ of scattered vector lengths and the two losses to cancellation are
\begin{equation}
 A_b=\sum_j|z_{j,b}|,\qquad
 L_{u,b}=A_b-\left|\sum_jz_{j,b}\right|,\qquad
 L_{{\rm ds},b}=|z_{{\rm d},b}|+\left|\sum_jz_{j,b}\right|-P_b .
 \label{eq:bandloss}
\end{equation}
Here $L_{u,b}$ measures cancellation within the scattered beam and $L_{{\rm ds},b}$ measures cancellation between beams. Defining $\Delta X=X_{\rm h}-X_{\rm s}$ gives $R=-\Delta L_u$ by Equation~(\ref{eq:release}), so the net rise is
\begin{equation}
 \Delta P=\Delta A+R+\Delta |z_{\rm d}|-\Delta L_{\rm ds}.
 \label{eq:budget}
\end{equation}
At $W=75^\circ$ in Figure~\ref{fig:width}, the four terms on the right of Equation~(\ref{eq:budget}) are $-1.14$, $+2.94$, $+0.44$ and $+0.01$ percentage points, respectively. The decrease in $A_b$ offsets part of the gain from weaker cancellation, so $R$ exceeds the net rise.

Each width in Figure~\ref{fig:width} uses 25 batches of 64,000 paths and 45 energy nodes. We repeat the first ten batches with the angular brightness ratios fixed at 2 keV, preserving the spectrum along the sightline and the incident $Q/I$ and $U/I$ in each direction. Using the 4 keV pattern instead gives a rise of 0.54--0.55 percentage points across the eight widths.

\subsection{Sightline columns and wind profiles}\label{app:column}

Two photoionization analyses of the same Neutron Star Interior Composition Explorer (NICER) and Nuclear Spectroscopic Telescope Array (NuSTAR) spectra give different ionized columns. We convert each to a Thomson depth using $\tau_{\rm los}=1.2\sigma_{\rm T}N_{\rm H}$.

With XSTAR, \citet[][Table~4]{kour} obtain $N_{\rm H}=(1.15$--$1.44)\times10^{23}$ cm$^{-2}$. The largest central value and its upper error limit give $\tau_{\rm los}=0.115$ and 0.123. With Cloudy, \citet[][Table~3]{ratheesh2024} obtain $\log_{10}(N_{\rm H}/{\rm cm}^{-2})=24.03$--24.04, giving corresponding depths of 0.875 and 0.938.

We adopt the largest upper limit, $N_{\rm H}=10^{24.07}$ cm$^{-2}$ or $\tau_{\rm los}=0.938$, to select sightlines. The foreground transmission template remains fixed.

The grid in Sections~\ref{sec:crossing} and \ref{sec:column} combines 11 angular profiles with 14 equatorial depths. We use ten Gaussian widths ($12^\circ$, $15^\circ$, $18^\circ$, $21^\circ$, $24^\circ$, $28^\circ$, $35^\circ$, $45^\circ$, $60^\circ$, $90^\circ$) and one exponential profile, $\tau(u)=\tau_{\rm eq}10^{-2.4u}$, extending the angular law of \citet{tomaru2024} over the hemisphere. The values of $\tau_{\rm eq}$ are 0.05, 0.10, 0.125 and a sequence from 0.25 to 2.75 in steps of 0.25. The six disk temperatures are $kT_{\max}=0.9,1.0,1.2,1.5,1.8,2.1$ keV.

For Figure~\ref{fig:bands}a the 11 common inclinations are $47.5^\circ$, $55^\circ$ and $60^\circ$--$80^\circ$ in steps of $2.5^\circ$. We add sightlines in this range at the four depths inferred from the lines and at $\tau_{\rm los}=0.10,0.25,0.48,0.68,1$. The depth limit retains 1541 of the 2140 geometries per spin, giving 3082 models for the two spins combined.

\subsection{Disk temperatures from the IXPE count spectrum}\label{app:fits}

For Figure~\ref{fig:bands}a we use 64,000 paths and 23 energy nodes per wind, including one disk return. We interpolate $\log I$, $Q/I$ and $U/I$ in $kT_{\max}$ with piecewise cubic Hermite polynomials. At each geometry we minimize the Poisson deviance of the 2--8 keV counts over the disk temperature, the neutral column and three detector normalizations.

To isolate the effect of the wind on the polarization, we substitute the polarization of the disk alone, retaining returning radiation, the fitted temperature and the channel weights of each model. The largest band rise among the 3082 models falls from 2.44 to 0.64 percentage points.

We also evaluate $\fscat$ and $P$ at 2 and 8 keV using the fitted temperature, first with the original paths and then with a finer disk grid and 240,000 independent paths. In 1083 models the decrease in $\fscat$ and the increase in $P$ each exceed three Monte Carlo standard errors in both calculations. Of these models, 18 reproduce the measured rise between the two IXPE bands within $1\sigma$.

We select the two groups in Figure~\ref{fig:bands}a independently. Within $1\sigma$ of the respective measurements, 16 models match $P_{\rm s}$ and 22 match $\Delta P$. Keeping these selections fixed, we recompute $A_{\rm s}$ and $R$ for Figure~\ref{fig:bands}b with 41 energy nodes and 96,000--192,000 independent paths per model. With 20 launch intervals, the median $R$ is 0.106 percentage points in the first group and 2.151 in the second.

Varying the number of intervals from 5 to 100 keeps $R$ below 0.14 percentage points in the first group and above 1.54 in the second. Widening the selections to $2\sigma$ gives 34 and 85 models, respectively. With 20 launch intervals, $R$ is then at most 0.32 percentage points in the first group and at least 0.97 in the second.

\subsection{Sampling the disk temperature independently}\label{app:variable}

For the lower panels of Figure~\ref{fig:bands}, we add $i=55.75^\circ$ to the inclination grid and interpolate the response-weighted Stokes spectra at intervals of 0.02 keV over $kT_{\max}=0.9$--2.1 keV.

We also sample Gaussian winds at $a_\ast=0.99$ with $\tau_{\rm los}=0.80,0.938,1.10,1.22,1.34,1.45$. For each inclination we adjust $\tau_{\rm eq}$ to obtain the chosen sightline depth and retain $\tau_{\rm eq}\leq2.75$. These additional models span inclinations of $60^\circ$--$80^\circ$ and widths of $10^\circ$--$60^\circ$. For this set we use $kT_{\max}=0.90,0.925,0.95,1.0,1.05,1.1,1.2,1.3,1.4$ keV.

We first retain models within $2.5\sigma$ of the measured $P_{\rm s}$. At each geometry we repeat the transport with a finer disk grid, 31 energy nodes and 100,000 new paths shared across the retained temperatures. At or below the adopted depth limit we recompute 2241 points at 292 geometries. Above the limit we recompute 1022 points at 306 geometries. Requiring the new $P_{\rm s}$ to agree with the measurement within $1\sigma$ leaves 786 and 403 points, respectively, all at $a_\ast=0.99$.

We use 45 energy nodes and $a_\ast=0.99$ for both examples in Section~\ref{sec:examples}. For model A we recompute a point below the limit with $(i,W,\tau_{\rm eq},kT_{\max}/{\rm keV})=(62.5^\circ,18^\circ,2.50,0.90)$ and 1.44 million paths. Model B extends the comparison to a larger column with $(72.5^\circ,24^\circ,2.75,1.20)$ and 3.2 million paths. The Monte Carlo standard errors on $R$ are 0.006 and 0.008 percentage points, respectively.

We compare the predicted and observed counts in four bands (2--3, 3--4, 4--6 and 6--8 keV). For each model we fit a common neutral column and one normalization per detector to minimize the largest absolute fractional residual across detectors and bands. This residual is 15.2\% for A and 1.8\% for B.

\section{Dependence on black hole spin}\label{app:spin}

We recompute the primary and returning radiation at $a_\ast=0,0.50,0.80,0.90,0.96,0.99$ using common wind paths. At fixed peak temperature we find 37 crossings near or below $40^\circ$ by extending the grid down to $6^\circ$ in $2^\circ$ steps.

From zero spin to $a_\ast=0.99$, the median $i_{\rm c}$ over 924 configurations rises from $54.5^\circ$ to $67.7^\circ$. Individual increases range from $3.2^\circ$ to $19.9^\circ$. Seven shifts between adjacent spins fall below three Monte Carlo standard errors. We resolve them using $4.8\times10^6$ paths per wind and $0.25^\circ$ steps near the crossover.

In order of increasing spin, 149, 267, 521, 724, 889 and 924 configurations show a rise in $P$ from 2 to 8 keV exceeding three Monte Carlo standard errors on both sides of $i_{\rm c}$. At zero spin, $P$ falls on both sides in 714 configurations.

In the shallower wind at $75^\circ$ and zero spin, the scattered polarized flux per unit total intensity rises by 2.010 percentage points from 2 to 8 keV, while the direct contribution falls by 0.360. The loss to cancellation between the beams increases by 2.656 percentage points, giving a net change of $-1.006\pm0.041$ points. At $a_\ast=0.5$, allowing one disk return reduces the increase in this loss from 2.60 to 0.92 points. The net change in $P$ then goes from $-0.573\pm0.039$ to $+0.901\pm0.038$ points.

We next hold the mass, accretion rate and color correction fixed. The peak color temperature then scales with the fourth root of the peak radiative flux. Setting $kT_{\max}=1.2$ keV at $a_\ast=0.99$ gives 0.338 keV at zero spin. Both reference winds now reach their lowest $i_{\rm c}$ at intermediate spin. At zero spin a narrow wind can have two crossings. For $W=15^\circ$ and $\tau_{\rm eq}=1$, the direct hardness peaks near $82^\circ$ and the two beams have equal hardness at $75.7^\circ$ and $84.7^\circ$.

\renewcommand{\UrlBigBreaks}{} 
\renewcommand{\UrlOrds}{\do\:\do\-}

\bibliography{winds}
\end{document}